\documentclass{article}

\PassOptionsToPackage{table}{xcolor}
\PassOptionsToPackage{numbers, compress}{natbib}
\usepackage[preprint]{neurips_2026}

\usepackage[utf8]{inputenc}
\usepackage[T1]{fontenc}
\usepackage{hyperref}
\usepackage{url}
\usepackage{booktabs}
\usepackage{amsfonts}
\usepackage{amsmath}
\usepackage{amssymb}
\usepackage{amsthm}
\usepackage{nicefrac}
\usepackage{microtype}
\usepackage{xcolor}
\usepackage{graphicx}
\usepackage{enumitem}
\usepackage{soul}
\sethlcolor{yellow}
\soulregister{\ds}{0}
\newcommand{\hlt}[1]{#1}
\soulregister{\ref}{1}
\soulregister{\eqref}{1}
\soulregister{\citep}{1}

\theoremstyle{definition}
\newtheorem{definition}{Definition}
\theoremstyle{plain}
\newtheorem{proposition}{Proposition}

\newcommand{\ds}{\textsc{ds}}
\newcommand{\Wwork}{W}
\newcommand{\Tspan}{T}

\title{Decision Span:\\ A Schedule-Independent Measure of Decision Time for LLM Agent Systems}

\author{%
  Swarna Kamal Paul \\
  Nagarro \\
  \texttt{swarna.paul@nagarro.com} \\
}

\begin{document}

\maketitle

\begin{abstract}
\hlt{Comparing LLM agent systems (a serial tool loop, a parallel ensemble, an orchestrator, or a
decentralized swarm) needs a resource axis. Wall-clock time folds in scheduling and hardware, while total tokens, call counts, and dollar cost
measure \emph{work}, not \emph{time}, scoring \mbox{$100$} calls in parallel like \mbox{$100$} in
series. We formalize \textbf{Decision Span (\ds{})}: the output-token-weighted longest path through
an agent system's generation DAG, up to the action that commits to the environment. As a span it
credits parallelism (branches count as \mbox{$\max$}, not a sum) and charges serial depth; measured
in decode steps it is schedule-independent, and it reads only the text flowing between calls, so it
fits any architecture. \ds{} separates a decision's span \mbox{$T$} (its time axis) from compute
work \mbox{$W$}, with \mbox{$P{=}W/T$} a parallelism index; we ground it in sequential-decision
theory (SPRT/DDM). On MATH-500 with a fixed model, \ds{} draws a distinction cost metrics cannot: parallel
breadth (self-consistency) reaches the same accuracy as serial depth at \mbox{$4.4\times$} lower
\mbox{$T$} without more work, and a \emph{genuine} multi-agent orchestrator beats self-consistency
under a \ds{} budget on fan-out tasks, while a single agent is preferable only at unbounded budget.
The work-optimal shape and the time-optimal shape differ, and only a span metric distinguishes them.}
\end{abstract}

\section{Introduction}

As LLM agent systems become common, evaluations are increasingly expected to report
a cost axis alongside accuracy \citep{holisticleaderboard, rigorousbench}. But
\emph{which} cost? For a single autoregressive call, the candidate measures roughly
agree. Once a task is handled by a \emph{system} of many calls, they stop agreeing.
This is the regime of tool loops, self-consistency, debate, orchestration, and
decentralized swarms, and here the usual measures diverge sharply.

\begin{itemize}[leftmargin=1.4em, itemsep=1pt, topsep=2pt]
\item \textbf{Wall-clock time} is not reproducible and says little about the
algorithm. It blends three separate things into one number: the \emph{scheduling}
choice (serial versus parallel execution), \emph{provider latency} (GPU speed,
queueing, jitter), and \emph{framework overhead}. Re-run the same code on a busier
endpoint and it reports a different ``efficiency.'' A number that moves this much while the system stays fixed
cannot be the time axis measurement.
\item \textbf{Total output tokens}, \textbf{LLM-call count}, and \textbf{dollar cost}
\citep{costofpass, morecalls} measure \emph{work}, meaning how much computation was
done. They are hardware-independent and reproducible, but they cannot tell $100$ calls
issued in parallel (fast) apart from $100$ issued in a dependent chain (slow), since
they give both the same number. They are cost axes, not time axes.
\end{itemize}

What is missing is a measure of how long a system's decisions \emph{must} take,
given only the algorithm's sequential structure and nothing about how the calls were
scheduled or how fast the hardware ran. This is exactly the \emph{span} of a parallel
computation \citep{brent1974, blumofe1999, clrs}, once we pick the right unit of
sequential work for LLMs. We argue that unit is the \textbf{output token}.
Autoregressive decoding produces token $n$ only after token $n{-}1$, so a generation's
decode is irreducibly serial, and its length is, to first order, its sequential time.
Prefill is a single parallel pass, so we charge it lightly or not at all
\citep{roofline, distserve}.

\paragraph{Why decision time is the quantity to measure.} The deeper reason to measure decision time comes from bounded rationality. A resource-limited agent should be judged not only by the decision it reaches, but by that decision \emph{after} subtracting the cost of the time spent reaching it \citep{simon1955, russellwefald1991, lieder2020}. When the binding resource is a deadline, the cost that matters is time along the critical path, not the total amount of computation, because work done off the critical path or in parallel is effectively free until a dependent chain runs past the deadline. Any metric meant to capture the price of deliberation must therefore measure that critical-path time directly. \ds{} is built to be exactly that measurement, and this is why the rest of the paper treats it as a decision-time axis rather than a cost axis.

\textbf{Decision Span (\ds{})} is the output-token-weighted longest
path through the data-flow DAG of an agent system's generations, restricted to the
path that reaches the action committing to the environment (Section~\ref{sec:metric}).
Because it is a span, parallel branches count as $\max$ and serial chains count as a
sum. Because the unit is decode steps, provider speed cancels out. Because edges are
read from the text flowing between calls, no per-architecture code is needed. \ds{}
reports two numbers from a single log: \hlt{Decision Span} $T=\sum_{\text{steps}}\ds{}$ and
compute work $W=\sum_g \text{out}(g)$, with $P=W/T$ measuring how much the design
overlaps its work.

Separating $T$ from $W$ resolves a tension in the current literature. Several recent
studies find that a single agent matches or beats a multi-agent system at equal budget
\citep{mast, trankiela, illusion}. But ``budget'' in those studies means \emph{work}
(tokens, dollars, or calls). On the \emph{time} axis, we show that the verdict can
flip: a parallel team can reach a target accuracy inside a per-decision deadline while
a lone agent thinking longer is still partway through its chain (a main finding, demonstrated
with a genuine multi-agent orchestrator in \S\ref{sec:e3}). Multi-agent
parallelism is not a way to get more accuracy per token. It is a way to convert extra
work into a shorter span, and that trade is visible only with a span metric.

\paragraph{Contributions.}
(1) We identify the output-token \emph{span} as the \hlt{time axis} for LLM agent
\emph{systems} and formalize \ds{}: a schedule-independent, architecture-agnostic span
over an arbitrary DAG of generations, restricted by an \emph{action-sink} to the
committed decision, with the $T/W/P$ decomposition (Section~\ref{sec:metric}).
Token-span costs have recently served as internal optimization signals for single-model
parallel reasoning \citep{apr, threadweaver, parason, asyncthink}; we generalize the
primitive to heterogeneous multi-call agent systems and recast it as a measurement
instrument (Section~\ref{sec:related}). (2) We ground it normatively in bounded rationality and
sequential-decision theory, covering matched-accuracy work optimality (with a span
corollary), deadline dominance, and a difficulty-dependent optimum, and we state plainly that ``lower
\ds{} is better'' is \emph{false} as a blanket rule (Section~\ref{sec:theory}; full proofs in \ref{app:proofs}).
(3) We provide \texttt{dsmeter}, a reference tracer and analyzer that computes
$T/W/P$ from a run's logs (Section~\ref{sec:method}); on the benchmark its span matches
the closed form for every shape (Section~\ref{sec:e0}). (4) On
MATH-500 with a fixed model we demonstrate the work--time duality and a
difficulty-dependent bounded-optimal span (E1--E2), show that a \emph{genuine} multi-agent
orchestrator beats self-consistency under a decision deadline while a single agent is
preferable only at unbounded time (E3, a main finding), and \hlt{report that at a realistic
token budget the mixture-of-agents interior and extra self-refine depth do \emph{not}
improve accuracy over a single chain \mbox{---} they spend \mbox{$3$--$6\times$} the span (and more work)
for the same answer, so they are Pareto-dominated} (Section~\ref{sec:experiments}).

\section{The Decision Span metric}
\label{sec:metric}

\paragraph{Generations and provenance.}
We model a run as a stream of \emph{generations} (single LLM calls). A generation
$g$ has output-token count $\text{out}(g)$, input-token count $\text{in}(g)$,
start/end timestamps, and a set of \emph{prompt segments} (assistant messages,
tool-result blocks, peer messages) copied into its prompt. The causal
predecessors of $g$ are the generations whose output it read:
\begin{equation}
\text{preds}(g) = \{\, A : t_{\text{end}}(A) \le t_{\text{start}}(g)
\ \wedge\ \exists\, \text{segment of } g \text{ sourced to } A \,\}.
\end{equation}
A segment is sourced to $A$ if it is a tool-result block carrying an id that $A$
issued, or if it matches $A$'s output text (an exact normalized hash, or failing that
a high $n$-gram overlap). Static system text and raw environment observations are step
\emph{inputs}, not outputs, so they correctly resolve to no predecessor. This single
rule recovers every coordination pattern with no architecture-specific logic: a self
tool-loop, an orchestrator calling a worker, delegation, event re-triggering, the case
where a peer sees what a teammate changed, and parallel agents working off one
snapshot (siblings with a common parent).

\paragraph{Definition.}
Let step $s$ contain generations $G_s$. With prefill weight $\alpha \ge 0$
(primary metric $\alpha{=}0$, decode-only),
\begin{equation}
\text{cost}(g,\alpha) = \text{out}(g) + \alpha\,\text{in}(g),
\qquad
\text{finish}(g) = \text{cost}(g,\alpha) + \!\!\max_{p\in\text{preds}(g)}\!\!\text{finish}(p),
\end{equation}
(the max is $0$ if $\text{preds}(g)=\varnothing$), computed over a topological order.

\begin{definition}[Decision Span]
$\ds{}(s) = \max_{g \in \text{sinks}(s)} \text{finish}(g)$, where $\text{sinks}(s)$
are the generations in $s$ that issue an \emph{action}, meaning an
environment-mutating tool call or the committed answer (all of $G_s$ if the step
declares none). Aggregate over
a run:
\begin{equation}
\Tspan = \textstyle\sum_s \ds{}(s), \qquad
\Wwork = \textstyle\sum_g \text{cost}(g), \qquad
P = \Wwork/\Tspan.
\end{equation}
\end{definition}

$\Tspan$ is \hlt{the Decision Span} (a time axis, what a deadline constrains), $\Wwork$ is compute cost, and
$P$ is parallelism. The \emph{action-sink} restriction is what makes $\Tspan$ a
decision-time measure rather than a total: off-path generations (background
learning, summarization, chatter that no committed action depends on) contribute to
$\Wwork$ but not to $\ds{}$, because no sink's critical path passes through them.

\paragraph{Two spans.} From the same log we compute the \emph{algorithmic span}
(weight $=$ output tokens; edges $=$ provenance) and the \emph{wall span} (weight
$=$ real $t_{\text{end}}-t_{\text{start}}$). The former is schedule-independent by
construction: two logically independent chains appear as parallel branches even if
the system happened to run them serially. The gap between the two is pure scheduling
overhead.

\begin{figure}[t]
  \centering
  \includegraphics[width=\linewidth]{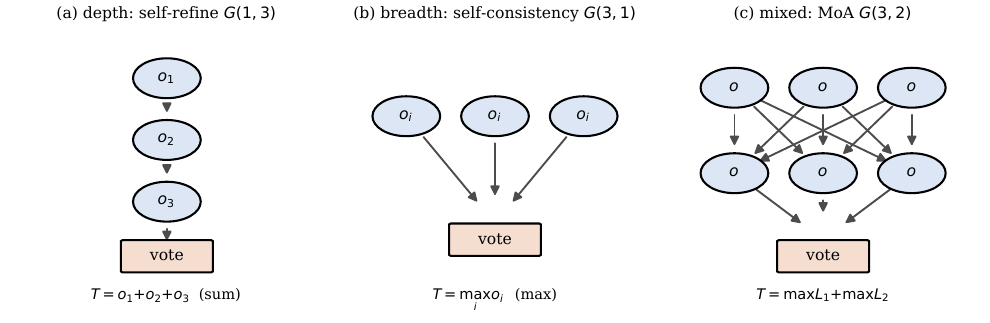}
  \caption{\textbf{\ds{} of three reasoning DAGs}, nodes weighted by output tokens
  $o$. Breadth (parallel siblings) counts as $\max$; depth (a dependent chain) counts
  as sum. The vote sink is non-LLM and adds $0$ span. (a) self-refine is pure depth;
  (b) self-consistency is pure breadth; (c) mixture-of-agents interleaves both.}
  \label{fig:schematic}
\end{figure}

\paragraph{A worked family.}
The experiments use one family $G(b,d)$: $b$ solvers per layer (parallel), $d$
serial layers, with a majority vote as the action sink
(Figure~\ref{fig:schematic}). Because layer $\ell{+}1$ depends on all of layer
$\ell$, the critical path passes through the largest node of each layer:
\begin{equation}
\label{eq:family}
\ds{}\big(G(b,d)\big) = \sum_{\ell=1}^{d} \max_{i \le b}\, o_{\ell,i},
\qquad
\Wwork\big(G(b,d)\big) = \sum_{\ell=1}^{d}\sum_{i \le b} o_{\ell,i},
\qquad P \approx b .
\end{equation}
The family's two extreme cases are the most common test-time-compute methods. $G(1,d)$ is
a single agent making $d$ serial passes (self-refine), where $\ds{}$ is a
\emph{sum}. $G(b,1)$ is $b$ agents sampling in parallel and then voting
(self-consistency \citep{selfconsistency}), where $\ds{}$ is a \emph{max}. The
interior cells $G(b{>}1,d{>}1)$ are debate and mixture-of-agents \citep{mad, moa}.
Equation~\eqref{eq:family} is the closed form. The general engine
(Section~\ref{sec:method}) computes the same value from the raw DAG for arbitrary
topologies, and we verify that the two agree.

\section{Normative grounding: bounded-optimality of decision span}
\label{sec:theory}

\paragraph{Relation to prior work.}
The graph object and the token unit are both prior art. \ds{} is the span
$T_\infty$ of the work--span model \citep{graham1969, brent1974, blumofe1999, clrs}
with the operation unit set to a single output token, and $T$, $W$, and $P{=}W/T$ map
onto Brent's span, work, and parallelism. Recent parallel-reasoning work already
measures a token-weighted critical path for LLMs \citep{apr, threadweaver, parason,
asyncthink, lamas}, and \citet{bestahoefler} import the work--depth model by name. We
therefore claim neither the span calculus nor the token-span primitive as new. Our
contribution is (i)~\emph{scope}: defining the span over an arbitrary DAG of separate
calls in a heterogeneous agent \emph{system}, not the fork/join threads inside one
model; (ii)~\emph{the action-sink restriction}, which scopes the span to the committed
decision and excludes off-path work from $T$; and (iii)~\emph{the normative and
evaluation use}, tying span to decision quality under bounded rationality (SPRT/DDM)
rather than using it as an optimization signal or a serving-throughput target
\citep{autellix, llmcompiler, parrot}.

\paragraph{Why the cost that binds is the span, not the sum.}
Bounded rationality judges the \emph{process}: the value of a computation is its
expected improvement to the decision, minus the cost of the time it takes
\citep{simon1955, russellwefald1991, russellsubramanian1995, lieder2020,
gershman2015}. Under a deadline, the cost that binds is time on the critical path, not
total tokens. A system may perform an arbitrary amount of off-path or parallel work at no cost to
the span, until a dependent chain runs past the deadline. \ds{} is the measured
realization of that critical-path time, and the deadline behavior we measure
(Section~\ref{sec:experiments}) is the quality-versus-time performance profile of
anytime computation \citep{zilberstein1996, hansenzilberstein2001}.

\paragraph{Work at matched accuracy, span by parallelism.}
Sequential-decision theory pins the normative target. In the sequential probability
ratio test \citep{wald1945} and its continuous form, the drift-diffusion model
\citep{ratcliff1978, bogacz2006}, a decision accumulates evidence until a boundary,
and the SPRT achieves the \emph{minimum expected number of samples} at a fixed error
rate. Crucially, a sample is a unit of \emph{evidence}, not of time: gathering the same
samples serially or in parallel does not change how many are needed. Mapping one output
token to one evidence increment, the bound therefore falls on \emph{work} $W$ (total
evidence), and span follows by dividing out parallelism.

\begin{proposition}[Matched-accuracy work optimality, and its span corollary]
\label{prop:sprt}
Suppose each output token in the generation DAG contributes a bounded i.i.d.\ increment
of log-likelihood-ratio toward the committed action, and the action commits when the
\emph{pooled} ratio crosses a fixed boundary. Then the committed decision is a
discretized SPRT over the pooled evidence, its sample size equals the work $W$, and by
SPRT optimality no procedure achieving the same accuracy has smaller expected $W$.
Since $\ds{}=W/P$, a \emph{serial} process ($P{=}1$) pays $\ds{}=W$ and inherits the
bound on its span, whereas a \emph{parallel} process pays the same evidence concurrently
at $\ds{}=W/P$, falling below the serial-optimal span whenever its parallelism outweighs
its evidence overhead.
\end{proposition}

The proof, a direct application of the Wald--Wolfowitz optimality
theorem, is given in Appendix~\ref{app:sprt}.

So ``lower \ds{} is better'' holds \emph{only} at matched accuracy \emph{and fixed
parallelism} --- a corollary of sequential-test optimality on the work axis --- and
never as a free-standing rule, since parallelism can always lower \ds{} by spending
more work. When accuracy is not
held fixed the opposite can happen: more test-time compute can raise accuracy on hard
problems \citep{snell2024, can1b}, and the optimal amount of \emph{sequential}
reasoning itself follows an inverted-U \citep{wu2025, overthinking}: accuracy first rises as the model
reasons more, peaks at a problem-dependent length, then \emph{falls} as still more
reasoning causes the model to over-think and revise correct answers into wrong ones.
We therefore make three bounded-optimality claims rather than a monotone one.
(a)~\emph{Matched-accuracy}, as above. (b)~\emph{Deadline dominance}: under a
per-decision budget $B$, a shape commits a complete decision only if its $\ds{}\le
B$, so lower-span shapes dominate more and more as $B$ tightens \hlt{(Proposition}~\ref{prop:deadline}\hlt{, Appendix}~\ref{app:deadline}\hlt{)}. (c)~A
\emph{difficulty-dependent optimal $\ds{}$}, not a universal minimum. A companion
notion follows: the \emph{intrinsic decision difficulty} of a task at quality $q$ has
two floors --- the evidence it requires, $W^\star(q)$ (SPRT-pinned and
architecture-independent), and the irreducible \emph{serial} part of that evidence, the
span at unbounded parallelism set by the longest dependency chain. A system's measured
$\ds{}$ sits between them, and span above the serial floor that parallelism does not buy
back is coordination waste.

\paragraph{Why $\ds{}$ must be decomposed.}
A single $\ds{}$ number is ambiguous, because two unrelated things both enlarge it.
In the sequential-test view above, evidence accumulates at some rate until it reaches a
commit boundary, so
$\ds{}=f(\text{difficulty}\!=\!1/\text{drift},\ \text{caution}\!=\!\text{boundary})$:
$\ds{}$ is large when evidence arrives slowly (a \emph{hard} problem, i.e.\ low
drift) and, independently, when the agent waits for a lot of evidence before committing
(an \emph{over-cautious} agent, i.e.\ a high boundary). A bare $\ds{}$ therefore cannot
tell a genuinely hard problem apart from a cautious agent over-thinking an easy one. We
never compare a bare $\ds{}$ across both factors at once: every empirical claim below
fixes one of them, holding accuracy fixed (which pins the boundary) to read
\emph{efficiency}, or holding the system fixed and binning items by externally assigned
difficulty to read \emph{task hardness}.

\section{Measurement and experimental setup}
\label{sec:method}

\paragraph{The tracer.}
\texttt{dsmeter} is a small tracer that fits into any agentic logic to measure its decision span. Every
agent system already sends its model calls through one place, a model API or a shared SDK
gateway, and \texttt{dsmeter} watches only that spot. On each call it records the output
and input token counts, the timing, and the id of any tool the call fired, plus two
markers that evaluation loops already have: a step boundary and a flag for the final
action.

To turn the calls into a graph, it prefers a real causal link, in
order of reliability: (1)~the tool-call id, the provider echoes back; (2)~an ambient marker
that remembers the last call in the flow and rides along into parallel async tasks; (3)~an
id carried inside the message when calls cross process boundaries; (4)~an explicit
hand-written link. The ambient marker in~(2) is a \emph{context variable}: a per-flow slot
that always holds ``the last call that finished here.'' A new call reads it to find its
parent automatically, and because Python copies a context variable into every child async
task, the parent link stays correct even when the flow fans out into concurrent calls.
Only when none of these links exists does the tracer fall back to matching text, so the
graph is the system's real data-flow rather than a guess. From that graph the analyzer
returns the numbers this paper uses: the span $T$, the total work $W$, their ratio
$P{=}W/T$ (how parallel the run was), and how $W$ splits into on-path and off-path work,
plus health checks (the fraction of edges that fell back to text, any orphan nodes, and
any impossible orderings).

\paragraph{Benchmark.}
We evaluate on MATH-500 \citep{hendrycksmath, lightman2024}, competition math problems
that come with human-assigned difficulty levels 1--5. We use the \emph{full} MATH-500, all
$500$ items ($43$ to $134$ per level). Recall that a shape $G(b,d)$ runs $b$ solvers in
parallel per layer (\emph{breadth}) stacked in $d$ serial layers (\emph{depth}); the full
\emph{grid} is every combination of $b$ and $d$. Its \emph{edges} are the pure strategies:
breadth only (self-consistency, $d{=}1$) and depth only (self-refine, $b{=}1$). Its
\emph{interior} ($b{>}1$ and $d{>}1$) runs several solvers in parallel and then has them
revise across rounds while reading each other's drafts, i.e.\ debate / mixture-of-agents
(MoA). Because the interior shapes are the most expensive, we run the full grid only on the
middle difficulty (level~3) and just the cheap edge shapes on the other levels; since every
shape is reconstructed from one shared pool of logged calls, this adds no calls. The model is \texttt{qwen3-30b-a3b-instruct} (reasoning off)
served through OpenRouter, held \emph{constant} across all shapes so that per-token
decode speed cancels from every comparison. Single-chain patterns decode at temperature
$0$; diversity patterns (self-consistency, MoA) decode at $0.7$ so that the parallel
samples differ, since otherwise voting would be a no-op. Answers are graded by boxed or
\texttt{ANSWER:} extraction with LaTeX normalization and a \texttt{sympy} equivalence
fallback, and the grader scores $500/500$ of the MATH-500 reference solutions correct.
We report bootstrap $95\%$ CIs over items and pin \texttt{PYTHONHASHSEED}.

\paragraph{The orchestrator.}
One experiment (E3) tests a genuine multi-agent system on a \emph{fan-out} task: we bundle
$K$ independent MATH-500 (L2--3) problems into one decision, so the answer is $K$
sub-answers and the work genuinely splits into parallel parts (a single problem does not
decompose). Three roles, each a plain call to the same model, handle it. A \emph{planner}
reads the bundle and rewrites it as a numbered delegation list, one line per sub-problem,
no solving, which pays the real coordination cost. It dispatches $K$ \emph{workers} that
run in parallel, each solving exactly one sub-problem and ending in a fixed
\texttt{ANSWER:} line; the workers are homogeneous (same prompt and model, differing only
in the sub-problem handed to them). An \emph{aggregator} then
reads the workers' answers and emits the combined $K$-line result, the decision's final
action. Its provenance graph is plan~$\to$~each worker~$\to$~aggregate, with the $K$
workers as parallel siblings, so span counts them as a \emph{max} while work counts them as
a \emph{sum}: span is $\text{plan}+\max_i\text{worker}_i+\text{aggregate}$ and work is
$\text{plan}+\sum_i\text{worker}_i+\text{aggregate}$. Accuracy is scored \emph{per part}
(mean over the $K$ sub-answers) so a larger bundle cannot distort the score.

\paragraph{What the experiments test.}
The four experiment groups build on one another. E0 first establishes the premise as a
measurement rather than a claim: on a fixed model, wall-clock time is not a stable time
axis but Decision Span is, so it is a metric one can trust. E1 then shows that work and
time are separate axes, since shapes that reach the same accuracy can differ several-fold
in span. E2 asks how the best shape changes with the problem, and finds that the span worth
spending grows with difficulty. E3 puts the metric to work on the paper's central question:
whether a true multi-agent system (the orchestrator above) beats parallel self-consistency
once a decision deadline binds.

\section{Experiments}
\label{sec:experiments}

\subsection{E0: Decision Span is invariant to scheduling and hardware}
\label{sec:e0}

Before the comparisons, we establish the paper's premise as a measurement rather than
an assertion. On a fixed model, wall-clock time does not measure a system's algorithm,
so it cannot serve as the \hlt{time axis}. \ds{}, read from output tokens on the
provenance DAG, is invariant to exactly the scheduling and hardware variation that makes wall-clock unusable as a time axis. The
control is simple: every row of Table~\ref{tab:e0} comes from the \emph{same} $7180$
generations on one model, so per-token decode difficulty is held constant and any
wall-clock movement below is scheduling or hardware, never the workload.

\begin{table}[t]
\caption{\textbf{E0: Decision Span is invariant to scheduling and hardware.} All rows use the same $7180$
MATH-500 generations on one fixed model, so per-token decode difficulty is constant
and every wall-clock swing is scheduling or hardware. \ds{} (output tokens along the
provenance DAG) is invariant to all of it.}
\label{tab:e0}
\centering
\small
\begin{tabular}{p{0.63\linewidth} r}
\toprule
probe (the algorithm held fixed) & result \\
\midrule
\multicolumn{2}{l}{\emph{A. Wall-clock does not measure the work done}}\\
same output length ($250$--$350$ tok), wall-time range & $1.41\!\to\!25.8$\,s \ ($18.3\times$)\\
same output \emph{and} input pinned ($66$--$81$ in tok) & $1.52\!\to\!15.8$\,s \ ($10.3\times$)\\
per-token decode speed, all calls & $4.6\!\to\!1332$\,ms/tok \ ($\sim\!293\times$)\\
fixed latency floor ($\le\!30$-token calls) & $\sim\!1.4$\,s (length-indep.)\\
wall-time vs.\ a call's own output tokens (Pearson $r$) & $0.76$\\
wall-time vs.\ input tokens (partial $r$, output fixed) & $\approx\!0$\\
\midrule
\multicolumn{2}{l}{\emph{B. The variance is scheduling, not contention}}\\
same DAGs: concurrent vs.\ serialized wall & $15490$ vs.\ $186865$\,s \ ($12.1\times$)\\
median ms/tok at $6$--$15$ / $16$--$30$ calls in flight & $18.6$ / $13.2$\\
\midrule
\multicolumn{2}{l}{\emph{C. \ds{} is invariant to scheduling and hardware, and validated}}\\
engine span vs.\ closed form $\sum_\ell \max_i o_{\ell,i}$, all shapes & exact match\\
provenance edges recovered (no fuzzy) & $9140/9140$\\
ranking stable across prefill weight $\alpha\in\{0,.05,.15\}$ & yes\\
\ds{} of the run under either schedule & one value\\
\bottomrule
\end{tabular}
\end{table}

Three facts follow, and each holds the algorithm fixed (Table~\ref{tab:e0}).
\textbf{(A) Seconds do not track the work.} \hlt{With output length pinned to \mbox{$250$--$350$}
tokens, wall-time still ranges from \mbox{$1.41$} to \mbox{$25.8$}\,s, an \mbox{$18.3\times$} swing for the
\emph{same} token count. Pinning the \emph{input} length as well (a \mbox{$66$--$81$}-token
window) leaves a \mbox{$10.3\times$} swing, so prompt size is not the confound: in a regression
wall-time \mbox{$\approx 530 + 17.5\,\text{out}$}\,ms the output length dominates and, once it is
controlled, input's partial correlation with wall-time is \mbox{$\approx0$}. Output length
explains about \mbox{$57\%$} of the wall-time variance, leaving \mbox{$43\%$} to scheduling and hardware;
per-token speed spans \mbox{$4.6$} to \mbox{$1332$}\,ms/tok (about \mbox{$293\times$}), and even near-empty calls
pay a fixed floor of roughly \mbox{$1.4$}\,s. So although wall-time correlates with a call's own
output length (\mbox{$r{=}0.76$}), at a \emph{fixed} token count it still swings \mbox{$18\times$} \mbox{---}
that residual is scheduling and hardware, not the algorithm.}
\textbf{(B) The swing is scheduling, not contention.} \hlt{The identical set of DAGs ran in
\mbox{$15490$}\,s of real elapsed time, whereas the individual call durations sum to \mbox{$186865$}\,s
(\mbox{$26$}\,s mean over \mbox{$7180$} calls) \mbox{---} a \mbox{$12.1\times$} overlap}, so real parallelism did happen. Yet per-token speed does \emph{not} rise with
concurrency (\hlt{\mbox{$18.6$} then \mbox{$13.2$}}\,ms/tok as more calls run at once). Concurrent
siblings therefore genuinely cost the \emph{max}, not the sum, which is exactly the
rule \ds{} applies to a parallel layer.
\textbf{(C) \ds{} is invariant to scheduling and hardware.} Because it weights output tokens on
the provenance DAG rather than the clock, the metric returns one value no matter how
the calls were scheduled. The engine span equals the closed form
$\sum_\ell \max_i o_{\ell,i}$ (Eq.~\eqref{eq:family}) exactly for every shape, edges
are recovered $9140/9140$ with no fuzzy matches, and the ranking is unchanged when
prefill is charged $\alpha$. The same run whose wall-clock varied by \hlt{\mbox{$18.3\times$}} has a single,
reproducible \ds{}. Wall-clock reflects scheduling and load, whereas the token-span
reflects the algorithm's decision depth, which is the axis used in every later experiment.

\subsection{E1: work and time are separate axes --- equal-accuracy shapes, different Decision Spans}
\label{sec:e1}

We fixed one model and one problem set (MATH-500 level~3, $105$ items) and run the \emph{same}
problems through six agent shapes that differ only in how their LLM calls are wired together.
For each we report the \hlt{Decision Span} $T$, work $W$ (total output tokens), the parallelism
$P{=}W/T$, and accuracy (Table~\ref{tab:atlas}). All six are \emph{shapes of a single agent}
attacking the whole problem with one model --- one chain (CoT), that chain revised
(self-refine, the \emph{depth} axis), or parallel self-samples that are voted (self-consistency,
the \emph{breadth} axis) or made to condition on one another (debate).

\begin{table}[t]
\caption{\textbf{E1 pattern atlas} (focus level~3, $105$ items). At a realistic token budget
all reasoning shapes reach $0.92$--$0.95$: a single chain-of-thought is the span-frugal
winner, self-consistency matches its accuracy, and extra self-refine depth and the
mixture-of-agents interior spend $3$--$6\times$ the span (and more work) for no accuracy gain.
Self-consistency decides in $\mathbf{4.5\times}$ less span than self-refine@5 ($1497$ vs.\
$6664$) at higher accuracy ($0.95$ vs.\ $0.92$). A cost metric (tokens or dollars) ranks
self-consistency as ``more expensive'' (higher $W$) and misses that it decides far faster at
no loss of accuracy.}
\label{tab:atlas}
\centering
\small
\begin{tabular}{lrrrc}
\toprule
pattern & $\ds{}$ ($T$) & $W$ & $P{=}W/T$ & accuracy [95\% CI] \\
\midrule
direct (answer only)              & 8.1    & 8.1    & 1.00 & 0.47 [0.37, 0.56] \\
chain-of-thought                  & 1187.1 & 1187.1 & 1.00 & 0.95 [0.90, 0.99] \\
self-consistency@5 (breadth)      & 1496.8 & 5699.3 & 4.25 & 0.95 [0.90, 0.99] \\
self-refine@3 (depth)             & 3923.1 & 3923.1 & 1.00 & 0.93 [0.89, 0.98] \\
self-refine@5 (depth)             & 6664.0 & 6664.0 & 1.00 & 0.92 [0.87, 0.97] \\
debate@$3{\times}2$ (MoA)         & 3189.9 & 7791.6 & 2.54 & 0.94 [0.90, 0.98] \\
\bottomrule
\end{tabular}
\end{table}

\hlt{The table's message is that essentially the same accuracy is reached at very different decision
times, and a cost metric ranks the shapes backwards. All reasoning shapes reach \mbox{$0.92$--$0.95$};
a single chain-of-thought gets there at the smallest span (\mbox{$1187$}), self-consistency matches its
accuracy while paying \mbox{$\approx$$4.8\times$} the work, and self-refine and debate spend
\mbox{$3$--$6\times$} the span \mbox{---} and, for debate, the most work of all \mbox{---} for no accuracy gain, so
for this model extra revision is wasted span rather than help. A scalar cost number sees
self-consistency's large \mbox{$W$} and labels it \mbox{``expensive,''} missing that it decides in far less
time at no loss of accuracy.}

\begin{figure}[t]
  \centering
  \includegraphics[width=0.68\linewidth]{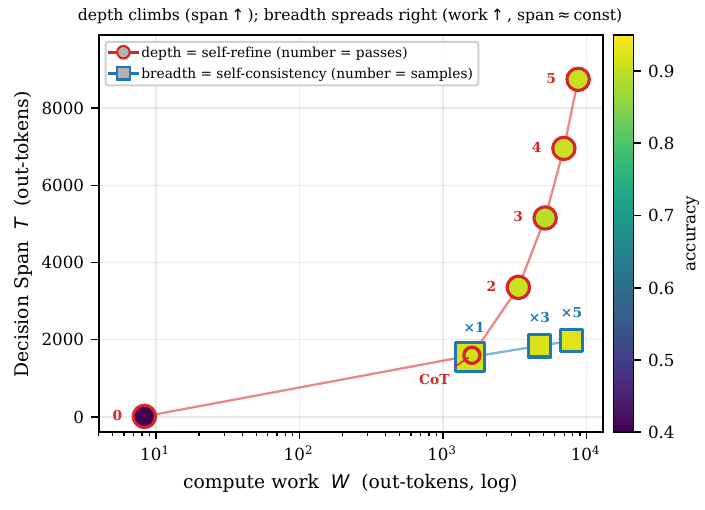}
  \caption{\textbf{Time $\neq$ cost} (all $500$ items). Every shape is one point in the
  (work $W$, \hlt{Decision Span} $T$) plane, coloured by accuracy; each point is labelled by its
  \emph{size} --- self-refine depth ($1$--$5$ passes, red circles) and self-consistency width
  ($1,3,5$ samples, blue squares). Adding \emph{depth} moves a point straight \emph{up}: more
  span, no better answer. Adding \emph{breadth} moves it \emph{right} at nearly constant height:
  more work, the same accuracy, the same decision time. The breadth edge SC5 reaches $0.92$ at
  $T{=}1973$ while the depth edge SR5 reaches only $0.90$ at $T{=}8750$ ($4.4\times$ the span,
  using more work), so deep self-refine is Pareto-dominated here; the token-frugal single agent
  is one short chain (CoT).}
  \label{fig:pareto}
\end{figure}

Figure~\ref{fig:pareto} makes the two axes explicit over all $500$ items \hlt{(so harder levels pull
the accuracies below, and the spans above, the level-\mbox{$3$} atlas values of Table~2)}. The two families move
in different directions: depth climbs the vertical (time) axis, breadth slides along the
horizontal (work) axis. \hlt{Averaged to their edges, breadth (SC5) reaches accuracy \mbox{$0.92$} at
\mbox{$T{=}1973,\ W{=}7873$} while depth (SR5) reaches \mbox{$0.90$} at \mbox{$T{=}8750,\ W{=}8750$}. The token-frugal single agent
is instead one short chain (CoT: \mbox{$0.91$} at \mbox{$W{\approx}1593$})}, which no multi-agent shape beats per
token at low budget. The work--time correlation across shapes is only \hlt{\mbox{$r{=}0.60$}}: work and time
are genuinely different axes, and opposite designs occupy opposite corners.

This resolves two results that sound contradictory by assigning each to an axis. On the
\emph{work} axis a single short chain is the most accurate per token, and paying $5\times$ the
work for a parallel vote buys at most a statistical tie at unbounded budget (\hlt{\mbox{$\Delta{=}{+}0.01$}}
for SC5 over CoT across all items): even within a single agent, extra breadth barely earns
its compute. On the \emph{time} axis breadth reaches the same accuracy in
\hlt{\mbox{$4.4\times$}} less span, so it wins the moment a decision deadline binds. The two never meet
because scalar cost metrics collapse the vertical (time) axis that separates them.
Section~\ref{sec:e3} turns this into a controlled test with a \emph{genuine} multi-agent system.

\subsection{E2: a difficulty-dependent optimal span (bounded-optimality)}

As in E1, the shape family is one model attacking the whole problem in different shapes
(self-refine depth, self-consistency breadth, and the debate interior) --- a \emph{single
agent}, not a decomposed multi-agent system --- so E2 asks when that single agent should think
longer, sample wider, or stop.

\begin{figure}[t]
  \centering
  \includegraphics[width=\linewidth]{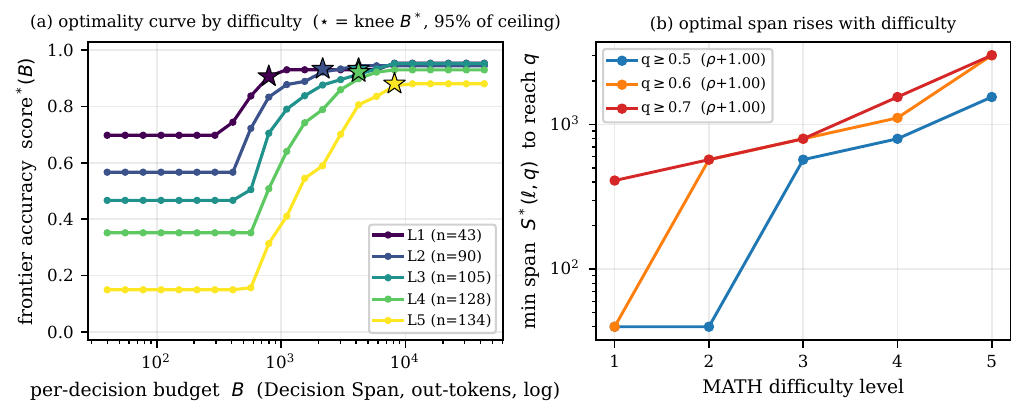}
  \caption{\textbf{Bounded-optimality, per difficulty} (all $500$ items). (a)~The
  empirical anytime frontier score$^*(B)$ --- the best truncated accuracy over the whole
  shape family at a per-decision span budget $B$ --- for each MATH level; $\star$ marks
  the knee $B^*$ (smallest span reaching $95\%$ of the level ceiling), which rises with
  difficulty (Spearman $\rho{=}{+}0.975$). (b)~The minimum span $S^*(\ell,q)$ to reach a
  fixed accuracy $q$ rises monotonically with difficulty.}
  \label{fig:optcurve}
\end{figure}

Bounded optimality predicts an accuracy-dependent \emph{optimal} span --- not a universal
minimum --- with a floor that rises with task difficulty, and both hold quantitatively
(Figure~\ref{fig:optcurve}). The minimum-span option (a direct
answer) is best on no level; each level's frontier climbs to a \hlt{level ceiling
(\mbox{$0.95,0.94,0.95,0.93,0.88$} for levels \mbox{$1$--$5$})}, and the span needed to reach a fixed
quality grows monotonically with difficulty (Spearman \hlt{\mbox{$\rho\ge{+}0.975$}}, up to ${+}1.00$). The optimal
\emph{shape} on the frontier shifts with both budget and difficulty. At the tightest budgets
only a direct answer has finished, so it tops the frontier by default; once a full chain fits,
\hlt{the frontier is carried by a single chain-of-thought or a self-consistency vote}. Multi-pass
self-refine (depth $\ge2$) and mixture-of-agents \emph{never} top the frontier at any level or
budget --- the depth and interior ladders are Pareto-dominated throughout --- so the frontier is
carried by a single chain on easy problems and by breadth on hard ones.

\subsection{E3: a genuine multi-agent system beats self-consistency under a span budget}
\label{sec:e3}

\begin{figure}[t]
  \centering
  \includegraphics[width=\linewidth]{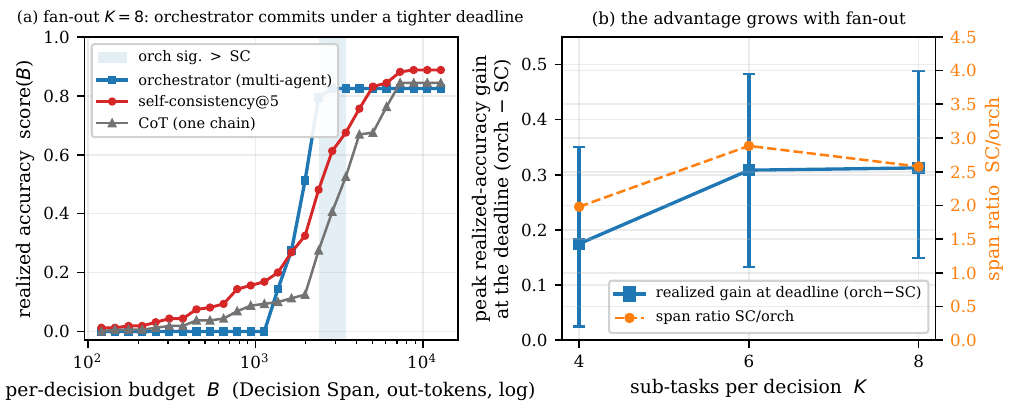}
  \caption{\textbf{E3: a true multi-agent system beats self-consistency under a span budget}
  (MATH-500 L2--3 fan-out bundles). (a)~For $K{=}8$, realized accuracy vs.\ a per-decision \ds{}
  budget $B$: the orchestrator (parallel workers) commits its full answer by $B\!\approx\!1800$ while
  self-consistency and the single CoT chain --- which must solve the whole bundle serially --- are still
  truncated by the deadline; shading marks where orchestrator $>$ SC at paired $95\%$ CI. (b)~The
  significant band widens with the fan-out $K$ and the peak advantage --- \emph{realized} accuracy
  at the decision deadline, \emph{not} the untruncated ceiling of Table~\ref{tab:orchestrator} ---
  rises to $+0.31$ at $K{=}6,8$ (marginal at $K{=}4$); at the peak budget the orchestrator has
  already committed its full answer ($\approx$$0.8$) while SC's whole-bundle samples are still
  mid-chain ($\approx$$0.5$), even though SC's eventual ceiling is higher. The span ratio SC$/$orch
  stays $\approx$$2$--$3\times$.}
  \label{fig:orchestrator}
\end{figure}

The results so far let self-consistency (breadth) win, but SC is arguably a \emph{single-agent}
decoding strategy (parallel samples of one model, no roles, no inter-agent communication). The
harder question is whether a \emph{true} multi-agent system --- distinct roles that communicate ---
can beat SC under a \ds{} budget. The key asymmetry: SC reduces \emph{error}, not \emph{span}; every
SC sample solves the \emph{whole} task serially, so its span is one full solution regardless of
structure. A decomposing orchestrator (planner $\to$ $K$ parallel workers $\to$ aggregator) splits
the work, so its span is one \emph{subtask}. On a \emph{fan-out} task where solution is long but
decomposable into parallel parts, the orchestrator's span is far below SC's, so under a deadline
between the two it commits a full answer while every SC sample is truncated. We test this by bundling
$K$ independent MATH-500 (levels $2$--$3$) problems into one decision and comparing a single
\emph{CoT} chain (one call, all $K$ parts), \emph{self-consistency@5} (five whole-bundle samples,
per-part vote), and the \emph{orchestrator} (\S\ref{sec:method}; Table~\ref{tab:orchestrator}, Figure~\ref{fig:orchestrator}).

\begin{table}[t]
\caption{\textbf{E3: orchestrator vs.\ self-consistency vs.\ CoT} on fan-out bundles of $K$
independent MATH-500 (L2--3) problems ($20$ bundles per $K$; per-part accuracy). The orchestrator's
span stays low (one worker plus fixed plan/aggregate overhead) while SC's grows with $K$ (each
sample does the whole bundle), so SC's span is $2.0$--$2.9\times$ the orchestrator's. Under a
per-decision \ds{} budget the orchestrator \emph{significantly} beats SC (paired $95\%$ CI) in a
mid-budget band that \emph{widens} with $K$ --- $B\!\in\![1814,2128]$ ($K{=}4$, marginal),
$[1990,2827]$ ($K{=}6$), $[2384,3464]$ ($K{=}8$), peak $+0.17/{+}0.31/{+}0.31$. At loose budget
SC's five-vote wins the accuracy ceiling ($0.88$--$0.91$ vs.\ the orchestrator's $0.82$--$0.87$).}
\label{tab:orchestrator}
\centering
\small
\begin{tabular}{clrrrc}
\toprule
$K$ & system & $\ds{}$ ($T$) & $W$ & $P{=}W/T$ & acc \\
\midrule
4 & CoT (one chain)       & 2273 & 2273  & 1.00 & 0.88 \\
4 & self-consistency@5    & 2604 & 10963 & 4.21 & 0.88 \\
4 & \textbf{orchestrator} & \textbf{1314} & 2570 & 1.96 & 0.85 \\
\midrule
6 & CoT (one chain)       & 3835 & 3835  & 1.00 & 0.78 \\
6 & self-consistency@5    & 4413 & 16763 & 3.80 & 0.91 \\
6 & \textbf{orchestrator} & \textbf{1530} & 3843 & 2.51 & 0.87 \\
\midrule
8 & CoT (one chain)       & 4045 & 4045  & 1.00 & 0.84 \\
8 & self-consistency@5    & 4706 & 19035 & 4.04 & 0.89 \\
8 & \textbf{orchestrator} & \textbf{1826} & 5043 & 2.76 & 0.82 \\
\bottomrule
\end{tabular}
\end{table}

Three things follow. (i)~A \emph{genuine} multi-agent system beats self-consistency under a
Decision-Span budget: the orchestrator's span ($\approx$$1300$--$1800$) is $2.0$--$2.9\times$ below
SC's ($2600$--$4700$), so for a mid-budget deadline it commits its full answer while SC's
whole-bundle samples are still truncated by that deadline, making the orchestrator's realized
accuracy higher in the band (peak $+0.31$ at $K{=}6,8$, paired CI excludes $0$; marginal at
$K{=}4$; Table~\ref{tab:orchestrator}). (ii)~The effect is \emph{structural}: the significant band \emph{widens}
with the fan-out $K$ and the peak advantage rises from marginal at $K{=}4$ to $+0.31$ at $K{=}6$
and $8$, exactly the regime \ds{} predicts --- high work-to-span (parallelism) with a binding
deadline, the genuine-multi-agent version of the deadline-bound regime the theory predicts
(\S\ref{sec:theory}). (iii)~The boundary is honest: at \emph{loose} budget SC's five-vote reaches a
higher accuracy ceiling ($0.88$--$0.91$ vs.\ the orchestrator's $0.82$--$0.87$, since isolated
workers make errors a vote corrects), so decomposition wins the deadline while SC wins at leisure --- the same
time-versus-ceiling trade the metric localizes throughout. The same engine scored this hierarchical
plan/worker/aggregate DAG with no shape-specific code, confirming \ds{} is architecture-agnostic.

\paragraph{Main finding: the single-agent advantage is scoped to unbounded time.}
A growing literature reports that a single agent matches or beats multi-agent systems:
single-agent LLMs outperform multi-agent pipelines on multi-hop reasoning at equal
\emph{thinking-token} budgets \citep{trankiela}; automatically-built multi-agent systems
underperform chain-of-thought self-consistency despite being up to $10\times$ more expensive
\citep{illusion}; and multi-agent systems add little over strong baselines while failing in
systematic ways \citep{mast}. The largest controlled study to date reaches the same verdict on the
work axis: across $260$ matched-compute configurations, \citet{kim2026outgrow} find the single-agent
baseline to be the most robust predictor of performance, with a $\sim\!45\%$ capability-saturation
threshold beyond which extra agents no longer help. Each of these comparisons lives on a \emph{work} axis --- tokens,
dollars, or calls --- with no decision deadline, that is, at effectively \emph{unbounded Decision
Span}. Read through \ds{}, the lesson is not that parallel agents are useless but that
\emph{parallelism does not buy accuracy per unit work}: at equal work, or equivalently when time
is free, extra agents earn at most a marginal, poor-value gain --- self-consistency only ties the
best single chain at unbounded budget (E1, \hlt{\mbox{$\Delta{=}{+}0.01$}}) while spending $5\times$ the work,
and \citet{illusion} report the same effect at $10\times$ cost. The moment a Decision-Span
deadline binds --- the ordinary case for interactive or real-time agents --- the verdict flips:
a system that spends its work \emph{in parallel} (self-consistency's breadth, or this
orchestrator's workers) commits a full answer while a lone agent is still mid-chain, and wins
outright (significant bands spanning $B\!\in\![1814,3464]$ across $K$, robust at $K\!\ge\!6$). So ``single $\ge$ multi''
is a statement about the \emph{work} axis under unbounded time and ``multi-agent wins'' is a
statement about the \emph{time} axis under a deadline; measured on different axes, the two do not
conflict. We state this as a main finding: \textbf{a multi-agent system earns its keep by buying
shorter decision time, not more accuracy per unit work, so whether it helps is decided by whether
a deadline binds.}

\subsection{Negative results}

\hlt{Two results run counter to a simple \mbox{``parallel always wins''} reading. First, the
\emph{mixture-of-agents interior does not help}: at a realistic token budget debate@\mbox{$3{\times}2$}
reaches \mbox{$0.94$}, statistically matching plain chain-of-thought (\mbox{$0.95$}) and self-consistency}
(Table~\ref{tab:atlas})\hlt{, but it spends the most work of any shape and \mbox{$\approx$$3\times$} the
span of a single chain, so it is Pareto-dominated rather than beneficial \mbox{---} the family's value
is the breadth \emph{edge} (self-consistency), not the interior. Second, \emph{depth does not
help}: extra self-refine passes leave accuracy essentially flat, drifting slightly \emph{down}
rather than up. Against a single chain (CoT), self-refine to depth \mbox{$3$} is \mbox{$-0.02$} over all \mbox{$500$}
items (paired \mbox{$95\%$} CI \mbox{$[-0.04,-0.00]$}): it revises \mbox{$16$} correct answers to wrong while fixing
only \mbox{$6$}, and no depth helps on any level. So the single-agent strength is a \emph{single}
chain, not a deep one, and each extra pass buys span without accuracy. The multi-agent advantage
is thus specifically a \emph{decision-time} advantage, and} \ds{} \hlt{is what localizes it rather
than assuming it.}

\section{Related work}
\label{sec:related}

\paragraph{Critical path over LLM programs (systems).}
The nearest neighbors build or schedule an inter-call graph in order to \emph{speed
up} execution. Autellix \citep{autellix} assigns each call a critical-path priority to
cut tail latency, but its unit is \emph{seconds} and it approximates dependencies with
a running scalar rather than tracking them. LLMCompiler \citep{llmcompiler} constructs
a DAG of tool tasks for parallel dispatch. Parrot \citep{parrot} \hlt{exposes inter-call data
dependencies to the serving layer as semantic variables}, ALTO \citep{alto} \hlt{streams partial
outputs across pipeline stages with aggregation-aware routing}, and PASTE \citep{paste}
overlaps tool execution with generation on the critical path. All of them use the same
``text flows between calls, so draw an edge'' primitive that \ds{} uses, but they use
it for optimization. \ds{} instead \emph{measures} the graph, in tokens, for
evaluation. Tree-of-thought and graph-of-thought \citep{tot, got} are reasoning DAGs
that \ds{} scores without modification.

\paragraph{Token-span metrics for parallel reasoning and agents.}
A parallel line of work, concurrent with ours, measures reasoning cost as a
token-weighted \emph{span} rather than a sum. Inside a single model, adaptive
parallel-reasoning methods report a ``sequential-tokens'' or longest-thread cost that
counts parallel branches by their maximum: APR \citep{apr}, ThreadWeaver
\citep{threadweaver}, Parason \citep{parason}, and Parallel-Probe \citep{parallelprobe}
all separate sequential (span) from total (work) tokens, and \hlt{ThreadWeaver additionally
reports a total-to-longest ratio (its \mbox{``self-parallelism speedup''}) that coincides with our \mbox{$P{=}W/T$}}.
AsyncThink \citep{asyncthink} defines a hardware-independent ``critical-path latency''
over a fork/join decoding DAG, and \citet{bestahoefler} import the classical
work--depth model to reasoning models by name (in FLOPs). Closest in scope, LAMaS
\citep{lamas} measures ``CP tokens'' along the critical execution path of a
\emph{multi-agent} system, and MPLM \citep{mplm} \hlt{compares fork-join and message-passing
reasoning schemes within a single model by their sequential-token depth}. These works establish the token-span primitive, but they
use it as an \emph{optimization signal or self-reported efficiency} for a specific
method and, except LAMaS, \emph{within a single model's} generation. \ds{} differs
in three ways that constitute our contribution: (i)~it is a general,
architecture-agnostic \emph{evaluation} instrument over an arbitrary DAG of separate
calls in a heterogeneous agent \emph{system} (tool loops, orchestration, delegation,
decentralized swarms), reconstructed from provenance with no per-architecture code;
(ii)~the \emph{action-sink} restriction scopes the span to the path reaching the
environment-committing action, excluding off-path and background generations from $T$
while keeping them in $W$, turning a latency proxy into a \emph{decision-time} measure;
and (iii)~we give the span a normative decision-theoretic grounding (SPRT/DDM) rather
than treating it as a bare proxy.

\paragraph{Efficiency metrics (evaluation).}
The competing axes are all scalar work. Cost-of-Pass \citep{costofpass} is expected
dollars per correct answer. \citet{morecalls} use
call count, and already find performance non-monotone in it. Multi-agent test-time-scaling
analyses \citep{wunderlich2026} report accuracy against a total, summed compute \hlt{cost} --- a
work axis that charges parallel and serial spend alike --- and note only that this theoretical
cost may diverge from real-world runtime. The field's agent leaderboards \citep{holisticleaderboard}
\hlt{report aggregate cost, not span; best-practice guides for agentic benchmarks}
\citep{rigorousbench} \hlt{scrutinize task validity but likewise ignore decision span}.
Table~\ref{tab:related} contrasts the axes: every incumbent is a scalar cost or work
number that scores $100$ parallel and $100$ serial calls identically, whereas \ds{}
is a graph-span (time) number that is orthogonal to, and composable with, a dollar
axis. The recommendation is to report both.

\begin{table}[t]
\caption{\textbf{What each axis measures.} Only a span metric separates time from
cost and credits parallelism run or not.}
\label{tab:related}
\centering
\footnotesize
\setlength{\tabcolsep}{5pt}
\begin{tabular}{lccccc}
\toprule
property & total tokens & \# LLM calls & wall-clock & Cost-of-Pass & \textbf{\ds{}} \\
\midrule
measures time (sequential depth)          & no  & no  & noisy & no  & \textbf{yes (span)} \\
separates time from cost                   & no  & no  & no    & no  & \textbf{yes ($T$/$W$)} \\
credits parallelism ($\max$ not sum)       & no  & no  & if parallel & no & \textbf{yes} \\
hardware/provider-independent              & yes & yes & no    & no  & \textbf{yes (decode)} \\
excludes off-path work                     & no  & no  & no    & no  & \textbf{yes (sink)} \\
\bottomrule
\end{tabular}
\end{table}

\paragraph{Bounded rationality and decision time.}
\ds{} operationalizes the cost of computation from metareasoning and
resource-rational analysis \citep{russellwefald1991, russellsubramanian1995,
lieder2020, gershman2015}, giving it a concrete, architecture-agnostic unit, and its
deadline curve is the anytime performance profile \citep{zilberstein1996,
hansenzilberstein2001}. Its normative target is sequential-test optimality
\citep{wald1945, bogacz2006}. ConSol \citep{consol} already uses SPRT to early-stop
self-consistency, which confirms that ``wasted span'' is real and removable over
samples, and \ds{} generalizes that scalar accumulator to an arbitrary generation
DAG. Test-time-compute scaling \citep{snell2024, can1b, monkeys} and the
reasoning-length inverted-U \citep{wu2025, overthinking} are why we claim
bounded-optimality and never a monotone. Difficulty-from-correctness measures
\citep{irt_llm, easy2hard} are complementary, since \ds{} is a \emph{process}
difficulty that the min-span frontier can be cross-validated against.

\section{Limitations}
\label{sec:limits}

The empirical study is deliberately narrow: one model, one reasoning benchmark, and a
single run over the full MATH-500 ($500$ items, $43$--$134$ per level). Bootstrap CIs
cover item variance but not re-run variance, so per-level effects on the smallest level
($L1$, $n{=}43$) should be read as directional. The DAG family covers self-refine,
self-consistency, mixture-of-agents, and a plan/worker/aggregate orchestrator (E3), but
not tool-using agents or decentralized swarms, where \ds{} is designed to apply but is
not yet measured. Cross-task deadlines, meaning an environment that advances on a
real-time clock, are the natural next experiment and are left to future work.
Proposition~\ref{prop:sprt} is a normative framing under a stated assumption, not an
empirical theorem about any particular model.

\section{Conclusion}

Evaluating LLM agent systems needs a time axis that is distinct from the cost axis,
and \ds{} supplies it: the output-token span of the generation DAG up to the
committed action, schedule-independent and architecture-agnostic, with $T$, $W$, and
$P$ read from a single log. It builds on the work--span calculus, and its novelty is
in the unit, the action-sink scope, and the normative use. On a fixed
model, \ds{} shows what scalar cost cannot: that parallel breadth and serial depth
reach comparable accuracy from opposite corners of the (work, time) plane, that the
work-optimal and time-optimal shapes differ, and that multi-agent parallelism helps
exactly when the binding constraint is a deadline. We release \texttt{dsmeter}
and the analysis so that the next agent-system comparison can report time, and not just
cost.

\bibliographystyle{plainnat}
\bibliography{refs}

\appendix
\renewcommand{\thesection}{Appendix~\Alph{section}}
\renewcommand{\thesubsection}{\Alph{section}.\arabic{subsection}}
\section{Proofs and formal properties}
\label{app:proofs}

This appendix collects the formal results behind the claims in
Sections~\ref{sec:metric} and~\ref{sec:theory}. The arguments are short and
self-contained; each states its assumption in plain words, gives the one-line reason it
is true, and then the proof. Throughout, \ds{} refers to the Decision Span of a step
(the output-token-weighted longest path to the committed action) and $T,W,P$ are as in
Section~\ref{sec:metric}.

\subsection{Sequential-test optimality bounds the work; parallelism sets the span}
\label{app:sprt}

\emph{Setup.} Fix a task and a target quality, written as a pair of error probabilities
$(\alpha,\beta)$ for the binary decision to commit or not commit the candidate answer.
As each output token is produced --- anywhere in the generation DAG, not only on the
critical path --- the agent revises its belief about which answer is correct. Let
$\Lambda_n$ be the accumulated log-likelihood ratio in favour of the eventually-committed
answer after $n$ tokens of pooled evidence, and $\delta_n=\Lambda_n-\Lambda_{n-1}$ the
evidence the $n$-th token adds. We use the single modelling assumption stated in the main
text:

\begin{quote}
\textbf{(A1)} each output token in the DAG adds a bounded evidence increment
($|\delta_n|\le c$ for a constant $c$) to the pooled ratio, and the agent commits at the
first count $N$ of pooled tokens at which $\Lambda_N$ leaves a fixed interval, i.e.\
crosses an upper boundary $a$ (commit ``accept'') or a lower boundary $-b$ (commit
``reject''). The count $N$ is total evidence, i.e.\ work $W$, gathered serially or in
parallel; the span it costs is $W/P$.
\end{quote}

Recall Proposition~\ref{prop:sprt}: under (A1) the commit rule is a sequential
probability ratio test (SPRT), its sample size equals the work $W$, and no procedure at
the same accuracy has smaller expected $W$; the span corollary $\ds{}=W/P$ then follows.

\emph{Why it is true.} Committing the instant the accumulated evidence
crosses a fixed threshold \emph{is} Wald's test, and Wald and Wolfowitz proved that
that test reaches any given accuracy with the fewest expected samples of any test at
all; here a ``sample'' is one output token of evidence, so ``fewest samples'' means
``least work $W$.'' Producing those tokens on one chain or across parallel branches
changes the span $W/P$, not the count $W$, so the bound is on work and the span
advantage of parallelism is a separate, architectural fact.

\begin{proof}
By (A1) the agent stops at
\[
  N=\min\{\,n:\ \Lambda_n\ge a\ \text{ or }\ \Lambda_n\le -b\,\},
\]
committing ``accept'' or ``reject'' according to the boundary it hits. This is exactly
the definition of an SPRT with continuation region $(-b,a)$ driven by the evidence
stream $\{\delta_n\}$ \citep{wald1945}. The test consumes $N$ increments before
stopping; each increment is one output token of evidence, and the total count of such
tokens is the work $W$ of the step (Section~\ref{sec:metric}), so $W=N$.

Now tune the boundaries so the test's error probabilities are exactly $(\alpha,\beta)$.
The Wald--Wolfowitz optimality theorem \citep{waldwolfowitz1948} states that among
\emph{all} sequential tests whose error probabilities are at most $(\alpha,\beta)$, the
SPRT simultaneously minimises the expected sample size under both hypotheses. Reading
each observation as one evidence token, every same-accuracy procedure --- serial or
parallel --- must therefore consume at least $\mathbb{E}[N]$ tokens of evidence in
expectation, i.e.\ has expected work $W\ge\mathbb{E}[N]$.

Finally, span is work divided by parallelism, $\ds{}=W/P$. A serial process has $P{=}1$,
so $\ds{}=W\ge\mathbb{E}[N]$ and the bound transfers to the span. A parallel process
gathers the same evidence concurrently: it still needs $W\ge\mathbb{E}[N]$ tokens, but
pays them at $\ds{}=W/P$, which drops below the serial optimum whenever $P$ exceeds the
factor by which the (non-adaptive) parallel scheme inflates $W$. This is the exact sense
in which breadth escapes the serial span bound (Section~\ref{sec:experiments}); the
irreducible floor on $\ds{}$ is the longest chain of \emph{dependent} evidence, which no
parallelism removes.
\end{proof}

\emph{Interpretation.} The result does \emph{not} say ``smaller Decision Span is always
better.'' What sequential statistics pin down is the \emph{evidence}: at a fixed
accuracy the expected \emph{work} $W$ has a floor, and a system spending more than that
is doing avoidable computation. Decision Span is that evidence divided by parallelism,
so above the task's irreducible serial depth it has no architecture-independent floor:
a serial process pays the whole SPRT bound on its critical path, while a parallel one
pays the same evidence concurrently and reaches a smaller span. This is why ``single
$\ge$ multi at equal work'' and ``multi-agent wins under a deadline'' are both true ---
they are the work axis and the time axis of the same bound --- and why the experiments
study a difficulty-dependent \emph{span} optimum at bounded parallelism
(Section~\ref{sec:experiments}), not a universal minimum.

\subsection{Deadline dominance}
\label{app:deadline}

\emph{Setup.} Impose a hard per-decision deadline $B$, measured in critical-path
tokens. A system may commit only if its critical path fits the budget; if the deadline
arrives first it must act on whatever finished. Describe a system $S$ by its untruncated
Decision Span $T(S)$ and its accuracy profile $q_S(B)$, the expected accuracy of the
answer it commits under budget $B$. We assume only that truncation never helps:
$q_S(B)\le q_S(\infty)$ for all $B$, with equality once $B\ge T(S)$ (a system that
finishes in time commits its full-quality answer).

\begin{proposition}[Deadline dominance]
\label{prop:deadline}
Let $S_1,S_2$ solve the same task with equal untruncated accuracy
$q_{S_1}(\infty)=q_{S_2}(\infty)=q^\star$ and $T(S_1)\le T(S_2)$. Then
$q_{S_1}(B)\ge q_{S_2}(B)$ for every budget \hlt{\mbox{$B\ge T(S_1)$}}, strictly so on the band
$T(S_1)\le B<T(S_2)$ whenever truncation strictly hurts $S_2$ there.
\end{proposition}

\emph{Why it is true.} Below the smaller span, both are cut off; above the larger span,
both finish and tie; in between, the short system has already committed its full answer
while the long one is still truncated, so the short system can only be ahead.

\begin{proof}
Consider three regimes of $B$. (i) $B\ge T(S_2)$: both finish, so both commit their
full answers and $q_{S_1}(B)=q_{S_2}(B)=q^\star$. (ii) $T(S_1)\le B<T(S_2)$: $S_1$
finishes, so $q_{S_1}(B)=q^\star$, while $S_2$ is truncated, so
$q_{S_2}(B)\le q^\star$; hence $q_{S_1}(B)\ge q_{S_2}(B)$, strict if truncation costs
$S_2$ anything. (iii) $B<T(S_1)$: both are truncated and we assert only
$q_{S_i}(B)\le q^\star$, so \hlt{no ordering holds in general and none is claimed. Combining
regimes (i) and (ii), \mbox{$q_{S_1}(B)\ge q_{S_2}(B)$} for every \mbox{$B\ge T(S_1)$}}.
\end{proof}

\emph{Interpretation.} At equal accuracy the lower-span system is \hlt{never worse for any deadline \mbox{$B\ge T(S_1)$}}
and is strictly better across the whole band $[T(S_1),T(S_2))$. This is the formal
content of the claim that parallelism helps under a deadline: breadth lowers $T$ at equal
accuracy, so it wins exactly when the deadline binds (Section~\ref{sec:experiments}).

\end{document}